\documentclass[%
 reprint, %
superscriptaddress,
 amsmath,amssymb,
 aps
]{revtex4-2}

\usepackage{wasysym}
\usepackage{hyperref}
\usepackage{lipsum}
\usepackage{csquotes}
\usepackage{graphicx}%
\usepackage{dcolumn}%
\usepackage{bm}%
\usepackage{gensymb}%

\usepackage{printlen} %
\usepackage{setspace}
\usepackage{amsmath}
\usepackage[capitalise]{cleveref}
\makeatletter
\AddToHook{cmd/appendix/before}{\def\cref@section@alias{appendix}\def\cref@subsection@alias{appendix}}
\makeatother

\usepackage{physics}
\usepackage{xspace}
\usepackage{xcolor}
\newcommand{\mv}[1]{\mathbf{#1}}

\newcommand\InPartS{\mbox{InPartS}}

\ExplSyntaxOn

\DeclareDocumentCommand{\tens}{m}
 {
  \tl_if_single_token:nTF { #1 }
   {
    \token_if_cs:NTF #1
     { \boldsymbol{\underline{#1}} } 
     { \mathbf{\underline{#1}} }     
   }
   { \mathbf{\underline{#1}} }
 }

\ExplSyntaxOff

\let\oldchi\chi
\let\chi\undefined
\DeclareRobustCommand{\chi}{{\mathpalette\irchi\relax}}
\newcommand{\irchi}[2]{\raisebox{\depth}{$#1\oldchi$}} %

\newcommand{\cs}{~}

\newcounter{myfigpanel}[figure]
\newcounter{myfigpanelonly}[figure]

\newcommand{\panelletter}[1]{\refstepcounter{myfigpanel}\label{#1}\refstepcounter{myfigpanelonly}\label{onlyletter:#1}\alph{myfigpanel}}
\newcommand{\panel}[1]{(\protect\panelletter{#1})}

\newcommand{\mycaption}[1]{\caption{\setcounter{myfigpanel}{0}\setcounter{myfigpanelonly}{0}#1}}

\crefalias{myfigpanel}{figure}
\crefname{myfigpanelonly}{panel}{panels}

\newcommand{\MPIDS}{\affiliation{Max Planck Institute for Dynamics and Self-Organization, Göttingen, Germany}}
\newcommand{\IDCS}{\affiliation{Institute for the Dynamics of Complex Systems, Göttingen University, Göttingen, Germany}}

\begin{document}

\title{Emergent trade-offs between expansion and separation phases for orientational order of proliferating disks}%

\author{Tobias B\"uchner}%
\MPIDS
\IDCS
\author{Lukas Hupe}%
\MPIDS
\IDCS
\author{Jonas Isensee}
\MPIDS
\IDCS
\author{Philip Bittihn}
\email{philip.bittihn@ds.mpg.de}
\MPIDS
\IDCS

\begin{abstract}

Collective dynamics in proliferating cellular matter are driven by volumetric growth, steric repulsion, and division-induced fluidization, which generate macroscopic orientational order when coupled with shape anisotropy.
While this is well established for permanently elongated cells, many dividing cells, including cocci and eukaryotic cells, are born roughly spherical and acquire shape anisotropy only transiently before division.
Here, we investigate collective alignment when cellular anisotropy is transient, using a minimal model of initially round cells that undergo isotropic expansion and anisotropic elongation sequentially without inheriting their division orientation. 
Under self-generated shear in confinement, we find an optimum in the nematic order parameter when cells grow isotropically for approximately 40\% of their lifetime.
We attribute this maximum to the interplay between finite alignment times and microscopic shear-rate fluctuations: randomized orientations at birth and brief elongation times limit alignment with the shear flow, while rapid isotropic expansion and undirected elongation locally perturb it.
Our results demonstrate how transient growth dynamics control macroscopic ordering and suggest a purely mechanical pathway by which cells could regulate alignment with external cues.
\end{abstract}

\maketitle

\section{Introduction}

While the development of multicellular colonies, such as bacterial biofilms and epithelial tissues, is guided by genetic blueprints, it is ultimately executed through physics~\cite{Persat_MechanicalWorldBacteria2015, Mammoto_MechanicalControlTissue2010}.
This process of self-organization requires the continuous injection and dissipation of energy at the local scale, making them prime examples of active matter~\cite{Marchetti_HydrodynamicsSoftActive2013a}.
However, the form of this activity can vary significantly within and between systems, ranging from self-propulsion and cell motility~\cite{Gompper_2025MotileActive2025} to chiral torques~\cite{Naganathan_ActiveTorqueGeneration2014, Li_ThreeDimensionalChiralMorphogenesis2024, Mecke_EmergentPhenomenaChiral2024} or active cellular contractions~\cite{Martin_PulsedContractionsActin2009, Heer_TensionContractionTissue2017}.

Recently, proliferation---defined as the combined volume growth and division of cells---has gained more attention as an additional active process that drives local dynamics in conjunction with mechanical interactions~\cite{Hallatschek_ProlActMat2023}.
As a hallmark of life, it is ubiquitous in tissues or biofilms, in particular during their (early) development stages~\cite{Yewdall_HallmarksOfLife2018}.

From a mechanical perspective, the physical influence of proliferation can be separated into three distinct sequential effects: Density injection, anisotropic elongation, and cell splitting.
First, density injection through continuous growth regulates tissue size~\cite{Elmarzkioui_SwitchNonproliferativeGrowth2025a, Potter_MechanismsSizeControl2001, Neufeld_CoordinationGrowthCell1998} and drives divergent flow fields that lead to self-crowding~\cite{Guirao_UnifiedQuantitativeCharacterization2015}, but can also directly guide tissue organization by spatially patterned growth-rates~\cite{Huang_DifferentialGrowthShape2018, Irvine_MechanicalControlGrowth2017, Savin_GrowthFormGut2011}.
Second, as cells anisotropically elongate prior to splitting into two, they exert anisotropic, extensile stress on their surroundings, which can drive global tissue deformation and shaping~\cite{Guirao_UnifiedQuantitativeCharacterization2015, Irvine_MechanicalControlGrowth2017}.
Third, the final splitting events rearrange cells locally, which fluidizes the cellular aggregates, allowing for easy stress relaxation~\cite{Guirao_UnifiedQuantitativeCharacterization2015, Ranft_DivisionFluidization2010, Firmino_CellDivisionDrives2016}.

While independently critical, coupling these mechanisms in dense environments drives novel forms of collective self-organization.
A classic model system is provided by quasi-two-dimensional colonies of proliferating rod-like bacteria, such as strains of non-motile \textit{E. coli}.
These locally align along their long axes to form highly ordered microdomains with rich topological defect dynamics~\cite{Dellarciprete_GrowingBacterialColony2018a, You_GeometryMechanicsMicrodomains2018a, Doostmohammadi_DefectMediatedMorphologiesGrowing2016}.
Alongside their alignment to external boundaries~\cite{Sheats_RoleGrowthRateAlignEColi2017, Volfson_BiomechanicalOrderingDense2008a}, this hallmarks the colonies as growing, active extensile nematics.
Even minimal, agent-based models of growing spherocylinders interacting purely sterically can accurately capture these dynamics~\cite{You_GeometryMechanicsMicrodomains2018a, You_ConfinementinducedSelforganizationGrowing2021a, Rahbar_MechanicalInteractionsGovern2026, Langeslay_StressAlignmentResponse2024a, Orozco-Fuentes_OrderIntermittencyPressure2013a, Isensee_StressAnisotropyConfined2022a}.
By providing complete state information, these models elucidate the complex interplay between growth- and division-induced stresses and their continuous relaxation via rearrangements and reorientation.
The effect of confinement has also been well explained, linking the boundary-controlled alignment to cells orienting along the principal axis of the shear rate of the collective flow~\cite{Langeslay_StrainRateControls2024a, Hupe_PredictionControlGeometryinduced2025a}.
Furthermore, exploring in part non-biological particle shapes has quantified how geometry dictates neighbor exchanges, reorientation, and orientational ordering~\cite{Isensee_SensitiveParticleShape2025a, Isensee_OrderShapeDependence2025a, Kuroda_EffectsCurvatureGrowing2025}.
Therefore, these purely steric agent-based models are not just accurate representations of elongated bacteria but have also emerged as a fundamental minimal model for proliferating active matter, in particular to study orientational ordering dynamics.

In stark contrast to the continuous elongation of rod-like bacteria, many proliferating collectives lack permanent intrinsic anisotropy.
Prominent examples include bacterial cocci and dividing eukaryotic cells, which are born roughly spherical and do not continuously elongate over their lifespans~\cite{Monteiro_CellShapeDynamics2015a, Ramos-Leon_HowSphericalBacteria2025, Ramkumar_CouplingChangesCell2016, Chugh_ActinCortexArchitecture2017}.
Because these cells actively increase in volume during the initial isotropic phase~\cite{Monteiro_CellShapeDynamics2015a, Zlotek-Zlotkiewicz_OpticalVolumeMass2015a, Tzu_CellGrowthSizeHomeo_2009, Cadart_VolumeGrowthAnimal2022b}, their growth dynamics are fundamentally two-staged: A period of purely isotropic volume expansion, followed by a transient anisotropic elongation upon division.
In eukaryotic systems, the macroscopic alignment of the axis of division is often indispensable for proper morphogenetic development, particularly during embryogenesis~\cite{Woolner_SpindlePositionSymmetric2012, Velloso_CellDivisionXenopus2026, Campinho_TensionorientedCellDivisions2013, Dasilva_OrientedCellDivisions2007, Panousopoulou_SpindleOrientationProcesses2014, Dona_InsightsMechanismsOriented2022}.

In nature, the axis of division is tightly regulated: Cocci division orientation is often guided by specific cell wall mechanics and internal symmetry-breaking~\cite{Ramos-Leon_HowSphericalBacteria2025, Monteiro_CellShapeDynamics2015a}, while eukaryotic division axes orient via a highly complex interplay of cell shape, cortical stresses, and intricate biochemical signaling~\cite{Dipietro_RegulationMitoticSpindle2016, Lechler_SpindlePositioningIts2021, Finegan_DivisionOrientationDisentangling2019a}.
Although detailed models exist to capture these specific pathways, our goal here is not to replicate a single biological system.
Instead---in line with foundational physical studies on permanently elongated bacteria---we seek to uncover the universal collective behaviors driven by the mechanics of a two-stage growth cycle.

To this end, we introduce a minimal agent-based model of initially round cells that explicitly decouples volume growth from the active elongation preceding division.
Within this framework, we isolate purely physical collective effects by assigning each cell a random initial division orientation and allowing it to reorient solely through passive mechanical torques during its anisotropic phase.
By independently varying the durations of these two phases, we systematically investigate collective alignment when cellular anisotropy is transient.
This aspect is often overlooked in conventional models, which typically assume either very rapid~\cite{Drasdo_MonteCarloApproach1995, Hoehme_DigitalTwinDemonstrates2023, Drasdo_RolePhysicsGrowth2007} or even instantaneous~\cite{Tjhung_AnalogiesGrowingDense2020, Malmi-Kakkada_CellGrowthRate2018, Li_RoleCellCycle2021, Drasdo_MonteCarloApproach1995, Hoehme_DigitalTwinDemonstrates2023, Drasdo_RolePhysicsGrowth2007} cell division, or maintain cell elongation throughout the entire cell cycle~\cite{Sunkel_MotilityinducedMixingTransition2025a, Hupe_MinimalMechanicallyConsistent2026}.

Here, we focus on sequential growth phases as a minimal model of the mitotic cell cycle, in which cells first double their volume isotropically before elongating under volume conservation.
To quantify ordering along an external bias, we confine these growing aggregates to channel domains, which establish a single preferred alignment axis, alongside bias-free circular domains for comparison.
Surprisingly, the transient long axes align best when cells grow isotropically for roughly 40\% of their lifetime, suggesting a purely mechanical way to tune collective order given the strong variability of mitotic phase durations across eukaryotic tissues~\cite{Sigoillot_TimeSeriesMethodAutomated2011a, Held_CellCognitionTimeresolvedPhenotype2010}.
In the following, we start with detailing the model and confinement setups, then analyze how cell shape, collective flow, and finite division timescales govern this ordering optimum, to finally discuss our conclusions.

\section{Methods}

\subsection{Agent-based Cell Model}
\label{sec:model}

\begin{figure}[ht!]
    \centering
        \includegraphics[width=\linewidth]{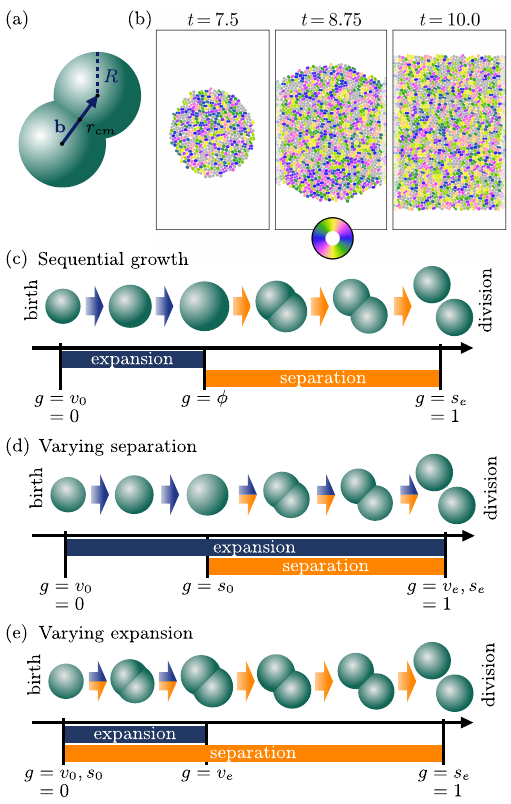}
    \mycaption{
        \panel{pan:SingleCell}~Schematic structure of two dimensional disk cell;
        \panel{pan:CellEvol}~Example simulation from initialization to the steady state (colored by orientation of the backbone axis);
        Schematic depiction of the evolution of cells in a \panel{pan:SeqGrSchematic}~sequential growth, \panel{pan:VSepSchematic}~varying separation and \panel{pan:VExpSchematic}~varying expansion simulation with their growth progress.
   }
    \label{fig:panel01}
\end{figure}

We base our agent-based simulations on the minimal \textit{disk-cell} model of Hupe et al.~\cite{Hupe_MinimalMechanicallyConsistent2026}, in which cells elongate and divide via the continuous separation of two overlapping disks from an initially round shape into a transient dumbbell.
A key advantage of this minimal geometric representation is that its smooth division process preserves force continuity throughout division, yielding a mechanically consistent description of cell proliferation.
Here, we keep the original steric interactions and overdamped equations of motion, but restructure single-cell proliferation to decouple isotropic volume growth from cell separation into two independent processes.

In both models, each cell consists of two disks of radius $R$---referred to as \textit{nodes}---joined by a backbone vector $\mathbf{b}$ connecting their centers about the cell's center of mass (\cref{pan:SingleCell}).
Separating the nodes elongates the cell to a total length of $ \Vert{}\mathbf{b}\Vert{} + 2R$, with the unit vector $\mathbf{\hat{b}}$ defining the orientation of its long axis.

The state of each cell is governed by an internal \textit{growth progress} parameter $g \in [0, 1]$, which acts as a normalized biological clock: $g=0$ denotes birth and $g=1$ triggers division (apoptosis is not considered in this work).
It is linearly coupled to system time via $\text{d}g = \alpha \, \text{d}t$, with the growth rate $\alpha$ of each cell being drawn at birth from a uniform distribution $U_{[0.75, 1.25]}$.
This stochasticity introduces natural cell-cycle variability, preventing the growth progress of cell lineages from synchronizing.
While cell-cycle synchronization is its own big topic in biological literature~\cite{Schindler-Johnson_CollectiveEffectsCell2024}, we want to isolate the emergent macroscopic dynamics in this study without interference from phase-locking artifacts.

In the original formulation of the model, volume growth and anisotropic division were implicitly coupled: The node radius $R$ remained constant throughout the cell cycle, and the volume increased solely through the elongation of the backbone according to $b = ||\mathbf{b}|| = 2R \cdot g$. 
To separate these mechanics, we explicitly define volumetric \textit{expansion} and volume-conserving node \textit{separation} as independent processes.
Expansion is governed by a volume growth progress $v(g) \in [1,2]$, prescribing the total cell volume $V = v(g)V_0$, while node separation is controlled independently by a separation progress $s(g) \in [0,1]$, determining the backbone extension $b = 2Rs(g)$.
Consequently, unlike in the original model, the node radius $R$ now changes dynamically over the cell's lifetime, following

\begin{equation}
\label{eq:RadEvolve}
    R(g) = \sqrt{\frac{v(g) \cdot V_0}{2(\pi - \mathrm{arccos}(s(g)) + s(g) \sqrt{1-s(g)^2})}},
\end{equation}

in two dimensions as a direct consequence of enforcing both constraints on the overlapping-disk geometry (\cref{app:ModelCalcs}).
By dynamically rescaling $R$ to compensate for changing disk overlap, this formulation decouples shape from size: $s(g)$ uniquely defines the cell geometry, while $v(g)$ independently sets the total cell volume.

For simplicity, we choose both volume growth progress and separation progress to be linear functions of the growth progress in this work

\begin{equation}
\label{eq:VSLinear}
\begin{split}
        &v(g) = 
        \begin{cases}
            1 & \text{for } g \leq v_0\\
            \frac{g-v_0}{v_e-v_0} + 1 & \text{for } v_0 < g < v_e\\
            2 & \text{for } g \geq v_e
        \end{cases}\\
        &s(g) = 
            \begin{cases}
            0 & \text{for } g \leq s_0\\
            \frac{g-s_0}{s_e-s_0} & \text{for } s_0 < g < s_e\\
            1 & \text{for } g \geq s_e
        \end{cases}.
    \end{split}
\end{equation}

\indent The proliferation dynamics of each cell is therefore globally determined by the four parameters in these functions: \textit{Volume growth start} $v_0$, \textit{volume growth end} $v_e$, \textit{separation start} $s_0$ and \textit{separation end} $s_e$.
However, since the full separation of the two nodes should always coincide with cell division, the separation end is always set to one ($s_e=1$).
Note that we do not explicitly model resting phases (e.g., the $G_0$ phase~\cite{Morgan_CellCyclePrinciples2007}).
Therefore, cells begin to grow in volume immediately after birth ($v_0=0$) and the separation has to start before or when the expansion has fully ended ($v_e \geq s_0$).

While this still leaves two free parameters, $v_e$ and $s_0$ with arbitrary overlaps between the phases, here, we limit our analysis to three distinct one-dimensional subspaces, which help us disentangle the contributions of volume expansion and cell separation on the collective dynamics:

The first of these is the above-mentioned \textit{sequential growth} case, a highly simplified model of the mitotic cell cycle.
Here, separation strictly follows the volumetric expansion without any temporal overlap, unifying the two free parameters into the single expansion fraction $\phi = v_e = s_0$, as shown in~\cref{pan:SeqGrSchematic}.

Unlike sequential growth, which eliminates any overlap between the two phases, the other two growth protocols isolate each process by letting its counterpart span the entire cell cycle.
Under \textit{varying expansion}, cells separate continuously from birth to division ($s_0 = 0$, $s_e = 1$) while the expansion duration $v_e$ is varied (\cref{pan:VExpSchematic}).
Conversely, under \textit{varying separation}, cells expand throughout their entire lifetime ($v_0 = 0$, $v_e = 1$) while the separation onset $s_0$ is varied (\cref{pan:VSepSchematic}).

With the single-cell geometry and growth defined, the multi-cell dynamics follow the original model's minimal assumptions~\cite{Hupe_MinimalMechanicallyConsistent2026}: Cell-cell interactions are purely steric and repulsive, exerting a Hertzian contact force $F \propto d^{3/2}$ based on the overlap distance $d$ between the nodes of neighboring cells.

Finally, the system is modeled in the overdamped regime.
We use the mobilities measured by L\"uders et al.~\cite{LuedersDumbbellMobilities2021} to map mechanical forces to node velocities.
The full state and trajectory of the system are obtained by integrating these velocities over time via an adaptive Euler scheme.

During this work, we choose the initial ($g=0$) cell diameter as the unit length, and normalize the simulation time $t$ by the average cell lifespan such that $t^{\text{div}} \approx 1$.
In addition, we choose the Young's modulus large enough relative to the viscosity to suppress large cell overlaps, keeping the collective close to the incompressible limit.
A list of numerical parameters and all other constant model parameters can be found in~\cref{app:SimParams}.

\subsection{Simulation Setup}

While steric interactions in dense proliferating collectives can generate local alignment spontaneously~\cite{Dellarciprete_GrowingBacterialColony2018a, You_GeometryMechanicsMicrodomains2018a, Doostmohammadi_DefectMediatedMorphologiesGrowing2016}, probing how single-cell growth phases affect a population's ability to follow an external directional cue requires a well-defined global bias.
To this end, we compare two complementary confinement geometries: a channel and a circular domain.
In the channel, net mass outflow is restricted to a single axis, generating a uniform extensile shear-rate field~\cite{Hupe_MinimalMechanicallyConsistent2026, Langeslay_StrainRateControls2024a} that seeds a global alignment bias along the channel axis~\cite{Isensee_StressAnisotropyConfined2022a, Volfson_BiomechanicalOrderingDense2008a, Orozco-Fuentes_OrderIntermittencyPressure2013a, You_ConfinementinducedSelforganizationGrowing2021a}.
Conversely, the circular domain enforces radially symmetric shear-free outflow inducing no preferred orientation, serving as an isotropic counterpart to isolate spontaneous local ordering from externally biased alignment~\cite{Hupe_PredictionControlGeometryinduced2025a, Isensee_OrderShapeDependence2025a, Isensee_SensitiveParticleShape2025a}.

For the channel geometry, we use a $40 \times 60$ cell-unit domain with absorbing boundaries at the top and bottom (the outlets), which remove cells upon crossing, and periodic boundary conditions laterally.
The periodic sides confine the colony laterally by suppressing net transverse mass flux, without introducing steric alignment at rigid walls and the resulting heterogeneities across the channel width~\cite{Zimmer_DimensionalityConfinementReshape2026}.
For the circular geometry, cells are confined within an absorbing circular boundary of radius $R_{\text{dom}} = 25$, chosen to yield a comparable steady-state population size.

All simulations are initialized with four randomly oriented cells placed near the domain center.
As shown in~\cref{pan:CellEvol}, the colony reaches a dynamic steady state of approximately $1300$--$2000$ cells by $t = 10$.
To exclude transient expansion effects, all analyses of the stationary properties is restricted to the steady-state window from $t_{\text{steady}} = 11$ to $t_{\text{end}} = 100$.

\section{Results}
\label{sec:results}
\subsection{Orientational Order}
\label{subsec:OriOrder}

\begin{figure}[h!]
    \centering
    \includegraphics[width=\linewidth]{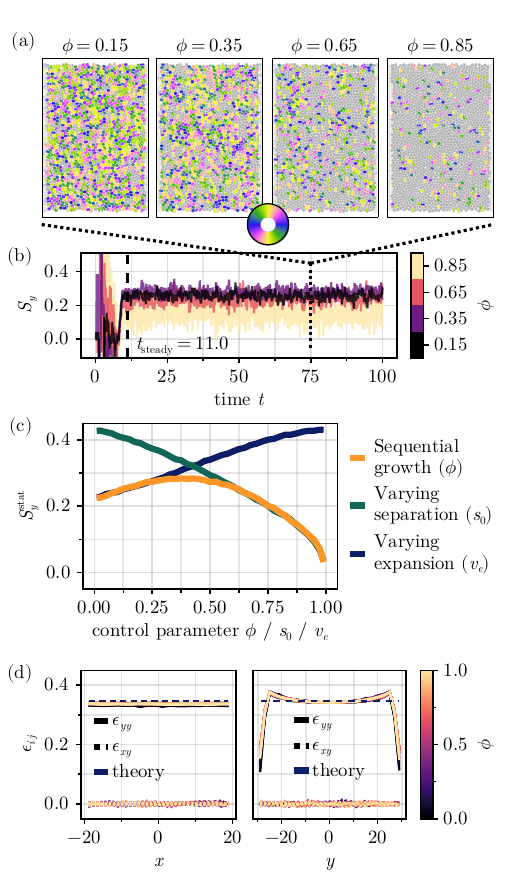}
    \mycaption{\panel{pan:SimPic_border} Snapshots of example simulation state at $t=75.0$ for different expansion fractions $\phi$, with cells being colored by their nematic orientation (color wheel).
    Round cells are colored gray, because they do not have a physical orientation.
    \panel{pan:Order_evolution} Evolution of the orientational order over time for the same four example simulations.
    All following time-averaged quantities only consider the time-span after the highlighted $t_\text{steady} = 11$.
    \panel{pan:DoF_chan} Average orientational order across all stationary snapshots for all three simulations sets with respect to their associated control parameter (For \textit{Sequential Growth Phases}: expansion fraction $\phi$, for \textit{Varying Separation}: separation start $s_0$ and for \textit{Varying Expansion}: volume growth end $v_e$). 
    \panel{pan:ShearRateSeqGr} Two independent components of the shear-rate tensor for sequential growth simulations along both the x and y-direction.}
    \label{fig:figure02}
\end{figure}

Because we expect the head-tail symmetric cells to purely align along their long axis, we capture the degree of orientational order with a \textit{nematic order parameter} analogous to classical liquid crystal theory~\cite{Gennes_PhysicsLiquidCrystals1993}.
For the channel domain, we specifically evaluate the scalar order projected along the channel axis ($y$-direction) to quantify ordering along the flow direction.
Furthermore, as the separation start (or equivalently the expansion faction $\phi$ in sequential growth) increases, the aggregate contains a growing fraction of purely round cells (compare snapshots in~\cref{pan:SimPic_border}).
Because the internal orientation is physically undefined for isotropic, non-elongated cells ($s=0$), including them would artificially dilute the measured order.
We therefore introduce a strict \textit{rejection weighting} to exclude these cells from the ensemble average:

\begin{equation}
\label{eq:order}
    S_y = \frac{1}{Z} \sum_{\alpha=1}^{N} \biggl( [s_\alpha \neq 0] \left( 2 \,\text{cos}^2(\theta_\alpha) - 1 \right) \biggr ),
\end{equation}

where $\theta_\alpha$ defines the angle between the backbone axis of cell $\alpha$ and y-axis and the Iverson bracket $[\,\dots ]$~\cite{GrahamKnuthPatashnik_ConcreteMathematics} enforces the neglecting of round cells.
Because the actual number of averaged particles is reduced through weighting, the average is not simply normalized with the particle number $N$, but the number of elongated particles $Z = \sum_{\alpha = 1}^N [s_\alpha \neq 0]$.

\cref{pan:Order_evolution} shows the temporal evolution of orientational order for four sequential growth simulations in the channel domain.
As expected, the degree of alignment becomes approximately constant after the channel domain is filled ($t \geq t_{\text{steady}}$) at different values.
The fluctuations become increasingly strong with larger $\phi$, which is purely a result of the diminishing statistics for short separation phases, where most of the aggregate is isotropic.

Consequently we avoid simply time-averaging the snapshot values of $S_y$ for the evaluation of the stationary orientational order, as this would be skewed by sample size fluctuations between the frames.
Instead, we compute $S_y^{\text{stat}}$ by pooling every cell present throughout the entire stationary regime ($t \ge t_{\text{steady}}$) into a single grand sum, ensuring a sufficiently large sample size to suppress the strong fluctuations of individual time steps.

The resulting steady-state order for all three simulation sets is depicted in~\cref{pan:DoF_chan} as a function of their control parameters.
Surprisingly, in the case of sequential growth phases, a maximum in alignment occurs at a expansion fraction of $\phi_{\text{max}} \approx 0.375$.
This is a highly non-trivial result, as it indicates that alignment is highest when cells grow isotropically for roughly 40\% of their lifetime. 

The varying expansion and separation curves provide initial insight into the mechanism behind this maximum, as they capture the isolated role of differently fast expansion and separation, respectively.
Both sets of data collapse almost perfectly onto the sequential growth curve, but in distinct regimes.
Because the varying expansion curve closely mirrors the initial rise, we can conclude that a longer expansion phase increases the collective alignment along the channel axis.
On the other hand, the varying separation curve displays the same decrease observed with sequential growth for increasing $\phi$, demonstrating that a later separation start, hence a shorter separation phase, diminishes alignment.
Both more rapid expansion and more rapid separation thus impair the ability of cells to order along the channel axis.
For sequential growth phases, this creates a fundamental trade-off with an optimum in the transition zone. %

Since alignment bias under channel confinement arises primarily from the global shear flow~\cite{Langeslay_StrainRateControls2024a, Hupe_PredictionControlGeometryinduced2025a}, one might expect the distinct ordering trends across expansion and separation regimes to be accompanied by marked changes in the mean collective velocity field.
Much like in an extensile nematic, cells align along the direction of largest shear, making the macroscopic shear rate
\begin{equation}
    \tens{\epsilon} = \frac{1}{2}\big(\nabla \mv{v} + (\nabla \mv{v})^T - (\nabla \cdot \mv{v})\tens{I} \big)
\end{equation}
the standard continuum predictor of orientational order.
Here, we compute $\tens{\epsilon}$ from centered differences of the velocity field, which we coarse-grain by area weighting onto a regular square grid with spacing $\Delta = 2$ and average over all stationary snapshots (see~\cref{app:VelFields}). Larger grid constants leave the results qualitatively unchanged, as long as they stay well below the system size.

However, despite the distinct ordering trends,~\cref{pan:ShearRateSeqGr} shows that the macroscopic shear rate is quantitatively identical across all sequential growth simulations.
In fact, the profile only deviates from the purely isotropic continuum theory (\cref{app:ContTheory}) near the open boundaries due to localized cell deletion.
Consequently, the long-time average flow is dictated purely by bulk mass production and channel geometry, remaining entirely blind to localized directional growth.

This striking decoupling of an invariant macroscopic strain rate from highly variable orientational order demonstrates that alignment cannot be captured by a continuum flow-alignment relation alone, and is instead governed by microscale mechanics.
Unlike standard liquid crystals---where nematic order couples directly to the coarse-grained velocity gradient---proliferating cells drive deformation from the inside out, generating macroscopic shear through two competing mechanisms: Directed local growth and fluid-like particle rearrangements.
A strict, one-to-one quantitative coupling between cell orientation and macroscopic shear only arises when rearrangements are fully suppressed and the axis of growth remains strictly constant—such as in the perfectly columnar structures formed by continuously growing, high-aspect-ratio spherocylinders~\cite{Isensee_StressAnisotropyConfined2022a}.
Our system, however, fundamentally breaks this solid-state assumption in three ways.
First, the low-aspect-ratio particles readily rearrange, fluidizing the local structure~\cite{Isensee_OrderShapeDependence2025a}.
Second, during transient isotropic growth phases, single cells inherently cannot generate directed microscopic shear via elongation.
Third, the division orientation is randomized at birth, driving a decay of orientational order on the division timescale.
Therefore, the massive shifts in orientational order observed across our simulations are a direct consequence of how the relative duration of the two growth phases alters the balance between growth-mediated and rearrangement-mediated shear.

\subsection{Orientational Order Correlation}
\label{subsec:OriOrderCorr}

On the microscopic level, orientational order is known to depend on particle shape, which alters local packing and particle-particle alignment~\cite{Isensee_SensitiveParticleShape2025a, Isensee_OrderShapeDependence2025a}.
While every cell in our model transitions identically from a sphere to a dumbbell, delaying separation increases the fraction of transiently round cells—altering the effective shape composition and lowering the time-averaged aspect ratio.

To probe how this shape distribution affects local packing without interference from channel-induced shear flows~\cite{Hupe_PredictionControlGeometryinduced2025a}, we perform simulations in circular, fully absorbing domains (\cref{pan:SimPic_border_r}).
Since with radial symmetry there is no predefined alignment axis, we extract the scalar nematic order $S^{\text{stat}}$ as the largest eigenvalue of the nematic tensor

\begin{equation}
\label{eq:QTens}
    \tens{Q} = \frac{1}{Z}\sum_{\alpha=1}^{N} [s_{\alpha} \neq 0] \left( 2\mv{b}_{\alpha} \otimes \mv{b}_{\alpha} - \tens{I} \right),
\end{equation}

where the sum runs over all elongated cells ($s_{\alpha} \neq 0$) across stationary snapshots and $Z$ denotes their total count.
Indeed, \cref{pan:DoF_round} shows that macroscopic order vanishes ($S^{\text{stat}} \approx 0$) for all sequential growth protocols, a result that holds equally when varying expansion or separation in isolation (\cref{app:SpatCellOrd}).

With global alignment absent, we quantify local particle-particle alignment via the spatial orientation correlation function~\cite{Isensee_OrderShapeDependence2025a}

\begin{equation}
\label{eq:OrderCorr}
    C_{\theta}(r) = \frac{1}{Z} \sum_{\{\alpha,\beta\}} [s_{\alpha} s_{\beta} \neq 0] \left( 2\cos^2(\theta_{\alpha} - \theta_{\beta}) - 1\right),
\end{equation}

where $\{\alpha,\beta\}$ denotes equal-time particle pairs separated by a binned center-to-center distance $r$, pooled directly across all stationary snapshots as before.
The Iverson bracket restricts the sum to pairs of elongated cells with a well-defined orientation ($s \neq 0$), and $Z$ is the total number of such valid pairs.

\begin{figure}[t!]
    \centering
    \includegraphics[width=\linewidth]{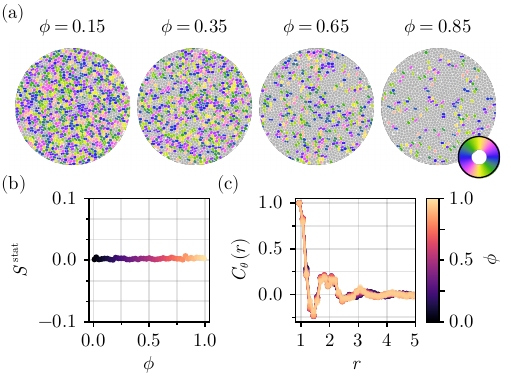}
    \mycaption{\panel{pan:SimPic_border_r} Four example snapshots of sequential growth phases with different expansion fractions $\phi$.
    \panel{pan:DoF_round} The degree of order in the round domain along its principal axis during the stationary state.
    \panel{pan:OCorr_round} Orientational correlation of the cells head-tail-symmetric backbones with different sequential growth phases with respect to the center-center distance $r$ averaged over time, as introduced by~\cref{eq:OrderCorr}.}
    \label{fig:figure03}
\end{figure}

\cref{pan:OCorr_round} displays $C_{\theta}(r)$ across all sequential growth simulations.
All curves collapse onto nearly the same profile, exhibiting only a minor horizontal shift attributable to a slight decrease in average cell size with higher expansion fraction $\phi$.
Each curve shows a rapid initial decay from short-range contact followed by damped oscillations at successive particle widths ($r \approx 2, 3, 4, \dots$), as expected for steric layering in dense granular assemblies~\cite{Isensee_OrderShapeDependence2025a}.
This quantitative invariance demonstrates that local neighbor-to-neighbor alignment is virtually unaffected by how expansion and separation are partitioned.
We conclude that changes in short-range steric ordering cannot account for the pronounced variations in global orientational order.

\begin{figure}[ht!]
    \centering
    \includegraphics[width=\linewidth]{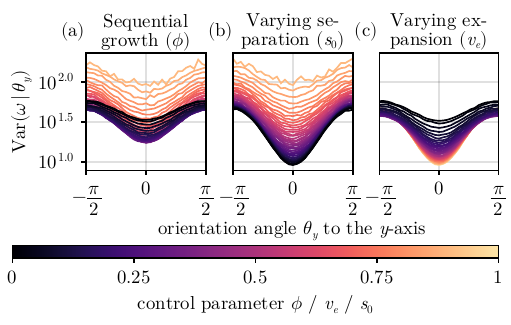}
    \mycaption{Variance of the angular velocity $\omega$ given the angle to the $y$-axis for \panel{pan:AngVelVar_sg} sequential growth, and for the separate variation of \panel{pan:AngVelVar_vsep} the separation and \panel{pan:AngVelVar_vexp} expansion length. The respective full conditional distributions are discussed in~\cref{app:AngVelDist}.}
    \label{fig:figure06}
\end{figure}

\begin{figure*}[ht!]
    \centering
    \includegraphics[width=\linewidth]{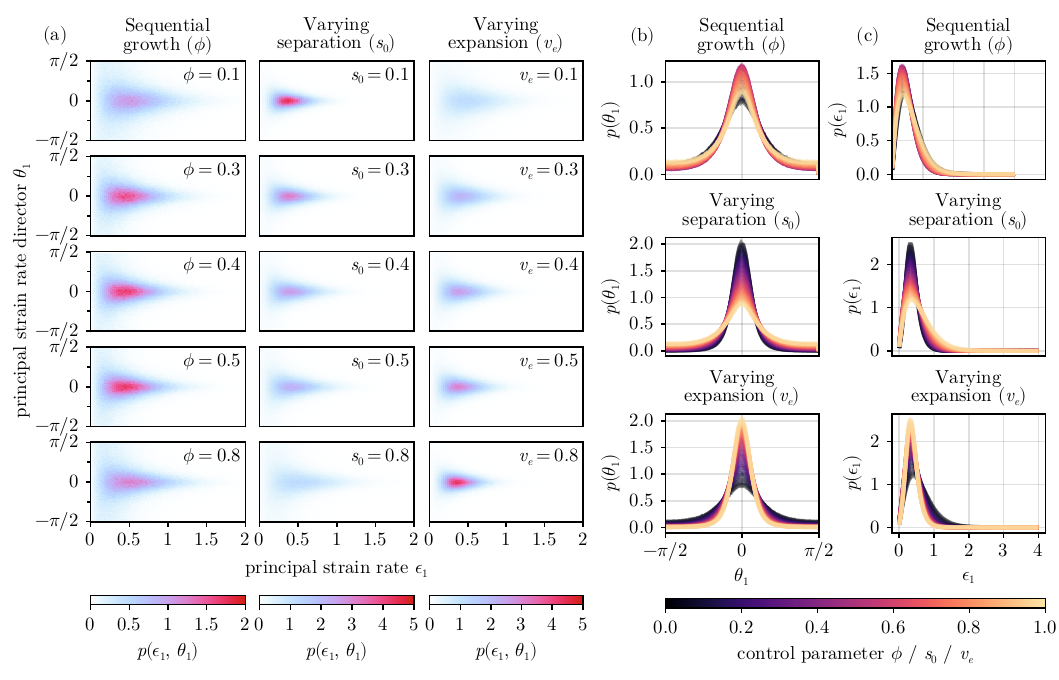}
    \mycaption{\panel{pan:SR_JointDists} The joint distribution of maximal principal shear $\epsilon_1$ and its direction $\theta_1$ (angle with respect to the y-axis) for examples of sequential growth, varying expansion and varying separation simulation sets.
    Marginal distributions of~\panel{pan:SR_DirDist} the principal direction (angle to the y-axis) and
    \panel{pan:SR_ValDist} the principal value of anisotropic strain rate for all different simulation sets.}
    \label{fig:figure04}
\end{figure*}

\subsection{Shear Rate Variations}
\label{subsec:StrainVars}

With static changes in average cell shape excluded, one way the time-dependent growth protocols could alter orientational order is by directly modifying the local shear flow cells align with. 
While the time-averaged shear rate remains invariant, individual cells do not sense a smooth continuum flow---they align in response to their instantaneous, local mechanical environment. 
Because surrounding neighbors reorient an elongated cell by exerting net torques, its angular velocity $\omega$ provides a direct measure of this single-cell rotational response. However, since the macroscopic shear flow defines a preferred alignment axis, a cell's baseline rotation rate depends on its angle $\theta_y$ relative to that direction: aligned cells tend to maintain their orientation with minimal rotation, while misaligned cells turn rapidly toward alignment. As a result, a poorly ordered colony naturally exhibits a broader distribution of $\omega$ even without stronger local fluctuations. To decouple this global alignment effect from variations in local mechanical forcing, we evaluate the conditional variance $\mathrm{Var}(\omega \mid \theta_y)$ in~\cref{fig:figure06}, which captures the leading-order rotational spread at a fixed orientation $\theta_y$ (the full distributions are detailed in~\cref{app:AngVelDist}).

Across all growth protocols, $\mathrm{Var}(\omega \mid \theta_y)$ drops steadily as $\theta_y$ approaches zero (\cref{pan:AngVelVar_sg,pan:AngVelVar_vsep,pan:AngVelVar_vexp}), underlining the weaker shear-driven rotation of flow-aligned cells. More importantly, across the entire angular range, the variance varies inversely with global nematic order: the separate shortening either the separation (higher $s_0$ in~\cref{pan:AngVelVar_vsep}) or expansion phase (lower $v_e$ in~\cref{pan:AngVelVar_vexp}) raises $\mathrm{Var}(\omega \mid \theta_y)$ at every angle, while sequential growth in~\cref{pan:AngVelVar_sg} displays the same non-monotonic trade-off as alignment, reaching a minimum near the ordering optimum at $\phi \approx 0.4$. Because orientation is held fixed, this upward shift directly reveals that non-optimal growth protocols generate stronger mechanical noise in a cell's immediate surroundings. Unlike continuously elongating rods, which drive smooth, steady anisotropic growth, our system pairs transient isotropic expansion with elongation along initially randomized axes. Both processes inject intermittent, uncorrelated perturbations into the surrounding colony, subjecting neighboring cells to random torques. 

While $\mathrm{Var}(\omega \mid \theta_y)$ captures this noisy rotational response at the single-cell level, it describes how individual cells react rather than the collective flow structure driving them. Because local alignment is governed by the surrounding tissue deformation, spatio-temporal fluctuations in the strength and orientation of the coarse-grained shear field directly destabilize the alignment axis and generate fluctuating torques across the colony. To quantify this collective cause independently of single-cell orientation, we next examine the local variability of the shear rate.

To this end, we compute the instantaneous shear rate tensor $\tens{\epsilon}$ at every spatial grid cell and stationary snapshot rather than averaging over time (\cref{app:VelFields}).
Instead of using frame-dependent Cartesian components, we extract the maximum principal shear rate $\epsilon_1$ (the positive eigenvalue of $\tens{\epsilon}$) and the angle $\theta_1$ of its extensile eigenvector to the $y$-axis, which directly measure the magnitude and angular deflection of local shear.
Combining all grid cells and stationary snapshots into a joint distribution of $p(\epsilon_1, \theta_1)$ then quantifies how strongly the local shear field varies across space and time. \Cref{pan:SR_JointDists} presents five representative joint distributions for sequential growth and under pure variation of expansion and separation respectively.
Across all parameters, these distributions are symmetric around the $y$-axis ($\theta_1 = 0$) and highly non-Gaussian.
This can also be seen in the marginal distributions of direction (\cref{pan:SR_DirDist}) and principal shear rate (\cref{pan:SR_ValDist}), which consistently feature a pronounced peak coupled with a heavy tail toward high shear rates.

To this end, we compute the instantaneous shear rate tensor $\tens{\epsilon}$ at every spatial grid cell and stationary snapshot rather than averaging over time (\cref{app:VelFields}). Instead of using frame-dependent Cartesian components, we extract the maximum principal shear rate $\epsilon_1$ (the positive eigenvalue of $\tens{\epsilon}$) and the angle $\theta_1$ of its extensile eigenvector to the $y$-axis, which directly measure the magnitude and angular deflection of local shear. Combining all grid cells and stationary snapshots into a joint distribution $p(\epsilon_1, \theta_1)$ then quantifies how strongly the local shear field varies across space and time. Here, we use the same spatial grid spacing ($\Delta = 2$) as before, as varying this resolution merely rescales the quantitative width of the distributions while leaving their qualitative trends across the control parameters unchanged.

\Cref{pan:SR_JointDists} presents five representative joint distributions for sequential growth and under pure variation of expansion and separation respectively. Across all parameters, these distributions are symmetric around the $y$-axis ($\theta_1 = 0$) and highly non-Gaussian. This can also be seen in the marginal distributions of direction (\cref{pan:SR_DirDist}) and principal shear rate (\cref{pan:SR_ValDist}), which consistently feature a pronounced peak coupled with a heavy tail toward high shear rates.

In the case of sequential growth, the distributions exhibit a clear qualitative shift at the parameter extremes: In regimes where either the expansion ($\phi$ small) or separation phase ($\phi$ large) is extremely rapid, the joint distribution broadens significantly compared to intermediate parameter values.
This geometric narrowing is similarly recovered when isolating the distinct growth modes.
In the varying expansion set---where cells separate continuously over their entire lifetime---the distribution concentrates significantly as the expansion phase lengthens (larger $v_e$).
Likewise, extending the separation phase (smaller $s_0$) in isolation also narrows the overall distribution in the varying separation simulation set.

A broader joint distribution $p(\epsilon_1, \theta_1)$ directly signifies stronger spatio-temporal fluctuations in both the magnitude ($\epsilon_1$) and orientation ($\theta_1$) of the collective shear flow. That this protocol-dependent widening mirrors the single-cell trends in $\mathrm{Var}(\omega \mid \theta_y)$ confirms these flow disturbances as the underlying cause of the rotational noise: because cells align with the local extensile strain direction, abrupt deflections of $\theta_1$ pull embedded cells away from the channel axis. 
Unlike long, permanently anisotropic rods that resist reorientation through persistent steric interlocking~\cite{Isensee_OrderShapeDependence2025a, Isensee_StressAnisotropyConfined2022a}, our short, transiently isotropic cells readily yield to these localized strain spikes via fluid-like rearrangements. These rearrangements compensate for the intense local strain spikes---keeping the macroscopic time-averaged flow invariant as required by incompressibility---while continuously scrambling cell alignment.

While these collective shear fluctuations explain why faster growth phases degrade alignment, a quantitative discrepancy remains for sequential growth. As shown by the marginal distributions in~\cref{pan:SR_DirDist,pan:SR_ValDist}, strain-rate fluctuations are minimized around $\phi \approx 0.5$, noticeably offset from the alignment optimum at $\phi_{\text{max}} \approx 0.375$. This mismatch indicates an additional competing mechanism that demands further investigation.

\begin{figure}[ht]
    \centering
    \includegraphics[width=\linewidth]{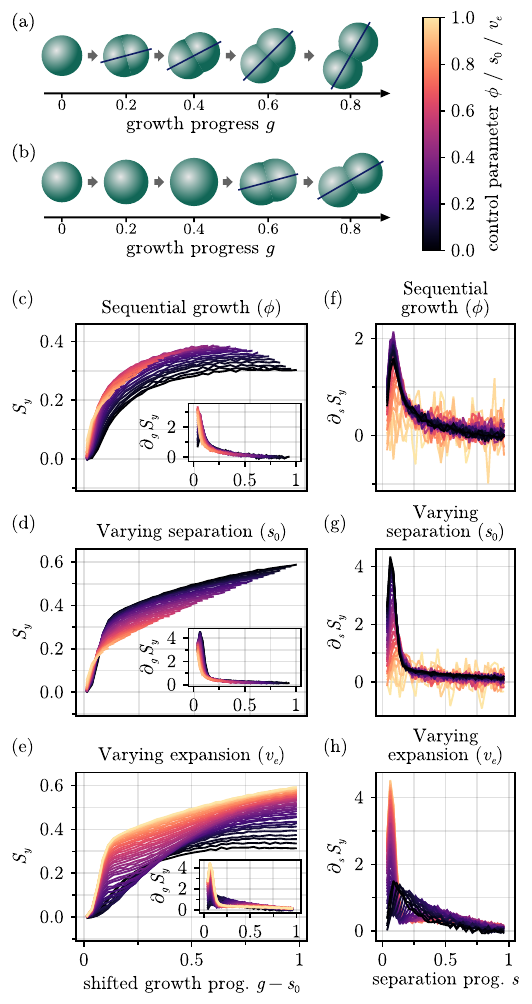}
    \mycaption{Sketches of cell alignment at constant rotation speed during sequential growth for expansion fractions \panel{pan:ACF_lower}~$\phi = 0.2$ and \panel{pan:ACF_higher}~$\phi = 0.6$.
    Orientational order $S_y$ as a function of the shifted growth progress $g - s_0$ for \panel{pan:OOD_border} sequential growth and under pure variation of \panel{pan:OOD_vsep} separation and \panel{pan:OOD_vexp} expansion, together with its rate of change in the inset.
    Additionally, the rate of change of order $\partial_s S_y$ as a function of the separation progress $s$ for \panel{pan:COS_border} sequential growth and under pure variation of \panel{pan:COS_vsep} separation and \panel{pan:COS_vexp} expansion.}
    \label{fig:figure05}
\end{figure}

\subsection{Cell Orientation Dynamics}
\label{subsec:OriOrderDyn}

Beyond contributing to local mechanical noise alongside rapid expansion, a shorter separation phase increasingly limits how long each cell has to align.
Because cells start out as isotropic spheres with no imposed orientational inheritance, each cell initiates elongation along a fresh, random axis---leaving only the duration of the separation phase to align with the local strain field before it divides again.
If this anisotropic phase is cut too short, the alignment process is prematurely aborted by the next division event.
This mechanism is illustrated in~\cref{pan:ACF_lower} and~\cref{pan:ACF_higher}.
Assuming a constant rotational speed, a cell with an earlier onset of separation (\cref{pan:ACF_lower}) has sufficient time to reach a highly ordered state.
Conversely, a later elongation (\cref{pan:ACF_higher}) lowers this alignment time, decreasing the time-averaged global order even if the local mechanical noise was minimal.

To track this alignment process directly, we bin the orientational order along the channel axis $S_y$ of all elongated cells ($s \neq 0$) across stationary snapshots against both the shifted growth progress $g - s_0$---which sets the onset of elongation to zero---and the separation progress $s$.
While $g - s_0$ reveals how alignment builds up over the elapsed elongation time, $s$ directly links orientational order to instantaneous cell geometry.

\cref{pan:OOD_border} shows the resulting order curves in terms of the shifted growth progress across all expansion fractions $\phi$.
In all simulations with sequential growth phases, the alignment of cells initially increases sharply when separation begins, eventually flattening out at later stages.
For expansion fractions significantly below the maximal order value ($\phi < 0.375$), the orientational evolution fully saturates, meaning that the particles have enough time in the anisotropic state to fully adapt to their mechanical environment.
However, for $\phi$ values around and especially above $\phi_{\text{max}} \approx 0.375$, the slope is already cut off in the rising regime.
This indicates that the theoretical maximum order dictated by the local shear rate field cannot be reached, as many cells divide before they have enough time to properly align.
This limitation imposed by a finite alignment window becomes even clearer when varying the separation duration in isolation while keeping expansion continuous throughout the cell cycle (\cref{pan:OOD_vsep}).
Here, none of the curves reach a zero-slope saturation plateau.
Instead, they follow nearly parallel trajectories reaching different final orientational order due to the different starting times of separation, as also highlighted by the collapse of the derivatives in the inset.
Because the overall shape of the alignment curve remains qualitatively unchanged across this parameter sweep, variations in the collective flow must only play a secondary role here.
Rather, the progressive drop in macroscopic order is a direct consequence of the shortened alignment window---and specifically, the reduced fraction of a cell's lifetime spent in the early stage of separation, where reorientation is fastest.

Finally, \cref{pan:OOD_vexp} shows the alignment evolution when cells separate continuously over their entire lifetime while the expansion duration $v_e$ is varied.
Here, alignment begins immediately at $g = 0$ and the available alignment window is identical across all runs, yet the curves diverge markedly depending on $v_e$: Rapid expansion (small $v_e$) saturates early at a low plateau, whereas slower expansion (large $v_e$) allows order to climb steadily throughout the cycle.
Because in this case the evolution of cell anisotropy and the total alignment window are both held fixed, these differences likely arise from variations in local shear-rate fluctuations discussed in the previous section rather than premature cut-off of the alignment process, although changes average particle volume may also play a role.

Despite large differences in overall alignment amplitude, all growth protocols exhibit the same two-stage profile: rapid initial orientation followed by a much slower secondary regime.
Plotting the alignment rate $\partial_s S_y$ against separation progress $s$ (\cref{pan:COS_border,pan:COS_vsep,pan:COS_vexp}) reveals that this initial surge consistently peaks at $s \approx 0.1$ before dropping into a slowly decaying tail.
Because $s$ uniquely parameterizes cell geometry, this invariant peak position points to a shape-driven crossover rather than a dependence on elapsed time or flow strength.
While single-cell and collective effects cannot be separated here, compact, nearly circular cells ($s \lesssim 0.1$) experience low rotational drag and little steric hindrance, whereas beyond $s \gtrsim 0.1$ both the growing aspect ratio and the deepening indentation between the two lobes increase rotational friction and allow neighbors to wedge into the side of the cell.
Unlike sequential growth and pure separation variation---whose post-peak tails collapse onto a single curve---varying only the expansion length splits the post-peak tail into two distinct regimes in~\cref{pan:COS_vexp}, likely reflecting collective flow effects rather than single-cell geometry.

From these findings, we conclude that a faster separation phase not only disturbs the local shear-rate field via strong fluctuations, but also directly weakens orientational order by shortening the time individual cells have to align.
Consequently, global order decreases further with a later onset of separation or larger expansion fractions in sequential growth.
In the latter, this dual mechanism explains why maximal order occurs at $\phi_{\text{max}} = 0.375$ rather than at the minimum of shear-rate fluctuations around $\phi \approx 0.5$: it is crucial to consider not only the mechanical environment cells experience, but also the finite time they have to adjust to it.
Additionally, this mechanism is confirmed in~\cref{app:OriRet}, where it is shown that the orientational order is increased and importantly the maximum order is shifted close to $\phi \approx 0.5$ if cells inherit their mother's orientation.

\section{Conclusion and Discussion}

We introduced a minimal agent-based model of disk-shaped cells that treats volume growth and anisotropic division as two distinct processes.
Since many round-born cells grow heavily during their isotropic phase before eventually elongating and dividing, we focused on the case where these growth phases are sequential: Initially round cells first double their volume during a purely isotropic expansion phase, followed by a volume-conserving elongation and eventual division.
Because orientational order is central in the development of cellular systems, in particular eukaryotic tissues~\cite{Woolner_SpindlePositionSymmetric2012, Velloso_CellDivisionXenopus2026, Campinho_TensionorientedCellDivisions2013, Dasilva_OrientedCellDivisions2007, Panousopoulou_SpindleOrientationProcesses2014, Dona_InsightsMechanismsOriented2022}, we considered alignment dynamics within a channel confinement, which is a well-studied way to introduce a global alignment bias through purely mechanical means.
Surprisingly, we find that cells achieve optimal alignment along the channel axis when they grow isotropically for approximately 40\% of their lifetime.
By independently varying the duration of the expansion and separation phases (while keeping the other phase continuous throughout the cell's life), we demonstrate that longer separation and longer expansion both individually enhance orientational order.
Consequently, when these phases are coupled sequentially, they create a fundamental trade-off that dictates the global alignment optimum.

To explain this non-trivial ordering maximum, we demonstrated that neither static particle packing nor the invariant time-averaged macroscopic flow can account for the dramatic shifts in global alignment. By separating the single-cell rotational response---quantified via orientation-conditioned angular velocity fluctuations---from its collective cause in the instantaneous shear-rate field, we traced these alignment shifts to intermittent microscale perturbations. Because cells alternate between purely isotropic expansion and elongation along initially randomized axes, shortening either growth phase generates intense, localized deformations that perturb the local extensile shear in both magnitude and orientation. Rather than aligning smoothly within a steady background flow, cells experience random torques from these spatio-temporal shear fluctuations, amplifying single-cell rotational fluctuations, persistently disrupting local alignment, and suppressing time-averaged macroscopic order.

Beyond the mechanical noise of the shear field, we identified a second crucial limitation: The finite alignment time inherent to sequential cell cycles.
Unlike permanently anisotropic particles treated in the literature~\cite{Isensee_OrderShapeDependence2025a, You_ConfinementinducedSelforganizationGrowing2021a}, cells in our system do not inherit their mother's orientation at birth.
Because they can only align with the flow during their active separation phase, their orientational window is strictly limited.
If this anisotropic window is too short, individual cells are forced to divide before they can fully adapt to the orienting channel flow.
Consequently, a longer separation phase drastically enhances overall orientational order simply because particles exist as elongated objects for a longer duration, affording them sufficient time to align.

Ultimately, the macroscopic alignment of these proliferating systems to an external shear flow is governed by a direct competition between these two mechanisms. 
When the expansion and separation phases are coupled sequentially, maximal global order emerges at an intermediate ratio of growth times. This optimum balances the need to minimize strong, localized shear-rate fluctuations (which disrupt order) with the need to maximize the duration of the anisotropic window (which allows alignment to occur in the first place). Broadly, our work demonstrates that collective organization in actively dividing tissues is profoundly sensitive to growth dynamics operating on short timescales. In addition to established factors such as static particle shape or persistent interaction forces, shifts in macroscopic order can be governed by a strictly limited orientational window and by transient, local deformations that average out on the macroscopic scale. 
This highlights that the specific temporal sequence of the individual cell cycle is not just a biological detail, but a fundamental mechanical driver of global cell organization.

Future work could generalize this mechanism by exploring the effects of sequential growth on permanently elongated particles, whose strong steric interactions enforce local alignment.
Specifically, it remains an open question to what extent intermittent, shape-conserving volume growth might disturb column formation in channel domains~\cite{Isensee_StressAnisotropyConfined2022a}, since these isotropic expansions rely on neighbor fluidity to relax. 

The current model of round-born cells also provides a natural starting point to investigate the mechanics of more complex biological cell cycles.
For instance, incorporating resting phases where cell-cycle progression pauses would introduce a sub-population of temporarily non-active cells, raising intriguing questions about how temporary passivity affects global orientational order.
Conversely, one could explore more intense mechanical transients present in eukaryotic tissues, such as non-linear exponential volume growth~\cite{Cadart_SizeControlMammalian2018b, Cadart_VolumeGrowthAnimal2022b}, or the rapid osmotic swelling~\cite{Zlotek-Zlotkiewicz_OpticalVolumeMass2015a, Son_ResonantMicrochannelVolume2015b, Taubenberger_MechanicsMitoticCell2020b} and cortical stiffening~\cite{Taubenberger_MechanicsMitoticCell2020b, Kelkar_MechanicsCellularActin2020} cells undergo to physically ``make space'' right before mitosis.
Finally, replacing the strictly clocked cell cycle with a mechanosensitive one---e.g., coupling progression to external pressure as done in previous work~\cite{Li_RoleCellCycle2021, Liedekerke_QuantitativeCellbasedModel2019}---could show a pathway for cells to self-regulate against these strong local deformations.

\section*{Code availability}
Simulations for this study were built in Julia\cs\cite{bezanson_julia_2017}, using the open-source simulation framework \href{http://hdl.handle.net/21.11101/0000-0007-FE49-A}{\InPartS}\cs\cite{hupe_inparts_2022}. The implementation of the agent-based models and example codes will be made available alongside the final publication.

\acknowledgments
We thank Ramin Golestanian and the Department of Living Matter Physics at MPI-DS for their support. We acknowledge support from the Max Planck Society as well as the Max Planck School Matter to Life, which is jointly funded by the Federal Ministry of Research, Technology and Space (BMFTR) of Germany and the Max Planck Society.

\bibliographystyle{apsrev4-2}

\newpage
\clearpage
\onecolumngrid
\appendix

\section{Full simulation parameters}
\label{app:SimParams}

\begin{table}[h]
    \begin{tabular}{c|c|c|c}
    Parameter & Symbol & Meaning & ~~Standard value~~\\
    \hline \hline
    Radius & $r_0$ & Radius at $g=0$ & 0.5\\
    \hline
    Young's modulus & $\Upsilon$ & External hardness of the cells & $10^{5}$\\
    \hline
    Internal hardness & $H$ & Internal cell hardness & $\infty$\\
    \hline
    Internal mobility factor & $M_{\text{int}}$ & Regulates internal mobility & $\infty$\\
    \hline
    Viscosity & $\eta$ & Viscosity of surrounding fluid & $0.05$\\
    \hline
    Growth rate retention & -- & Inheritance of growth rate & $0$\\
    \hline
    ~~Growth rate distribution~~ & ~~$p_\alpha(g=0)$~~ &  ~~Growth rate distribution at $g=0$~~ & $U_{[0.75, 1.25]}$\\
    \hline
    Orientation retention & $\mu$ & Inheritance of orientation & 0\\
    \hline
    Spatial displacement & $\text{d}x$ & Maximal displacement in a single step & $0.0001$\\
    \hline
    Time step & $\text{d}t_{\text{max}}$ & Maximal time step & $0.01$
    \end{tabular}
    \caption{Summary of all non-growth static simulation parameters, listing their symbols, definitions, and default values. Aside from the numerical integration parameters ($\text{d}x$ and $\text{d}t$), all model parameters follow standard values of the original \textit{disk-cell} model~\cite{Hupe_MinimalMechanicallyConsistent2026}. In particular, infinite internal hardness and mobility turn off the internal spring and strictly fix the backbone length to its rest length, ensuring exact cell volume, while zero orientation retention enforces a fully randomized division angle at birth with no bias toward the mother cell's orientation. We integrate the system using an adaptive Euler scheme in our in-house framework \href{http://hdl.handle.net/21.11101/0000-0007-FE49-A}{\InPartS}\cs\cite{hupe_inparts_2022}, where the maximum cell displacement between consecutive steps is bounded by $\text{d}x$ and the overall time step remains strictly below $\text{d}t_{\text{max}}$.}
    \label{tab:parameters}
\end{table}
\section{Additional model calculations}
\label{app:ModelCalcs}

In this section we show the calculation of radius formula~\cref{eq:RadEvolve}.
This incorporates the volume factor $v = v(g)$ parameterizing the dumbbells volume via $V = V_0 \cdot v$ (since we are in 2D this is really an area, but we keep this notation for generality) and its elongation $b = 2R \cdot s$ with the separation progress $s=s(g)$, as introduced in~\cref{sec:model}.

First, we have to write a general volume formula for a dumbbell built from two overlapping nodes of the same radius $R$, which are exactly $b$ apart.
Because both disks are of the same size, the overlap is symmetric about the axis perpendicular to $\mathbf{b}$ at $b/2$.
One half of this overlap is then a circular segment of height $h$, whose area is given by~\cite{Zwillinger_CRC2002}

\begin{equation}
    V_{\text{cap}} = R^2 \arccos (1 - h/R) - (R-h)\sqrt{2Rh - h^2}.
\end{equation}

Since a single overlap has to be of height $h = R-b/2$ and $s = b/(2R)$ we can trivially rewrite this expression in terms of the separation progress to

\begin{equation}
    V_{\text{cap}} = R^2 \biggl( \arccos(s(g)) - s(g) \sqrt{1 - s(g)^2} \biggr).
\end{equation}

Therefore, the area of the dumbbell can be written as the summed area of the two disks minus twice this segment area, which corresponds to

\begin{equation}
    V_{\text{dumbbell}} = 2\pi R^2 - 2 V_{\text{cap}} = 2R^2\biggl( \pi - \arccos(s(g)) + s(g) \sqrt{1 - s(g)^2} \biggr).
\end{equation}

Because we enforce $V_{\text{dumbbell}} = V_0 \cdot v(g)$, we find the final formula by replacing the rhs. and reordering for the radius

\begin{equation}
    R(g) = \sqrt{\frac{v(g) \cdot V_0}{2(\pi - \arccos(s(g)) + s(g) \sqrt{1 - s(g)^2})}},
\end{equation}

which is exactly the expression in~\cref{eq:RadEvolve} in the main text.
\section{Measurement of channel velocity and shear rate tensor}
\label{app:VelFields}

\begin{figure*}[htbp]
    \centering
    \includegraphics[width=\linewidth]{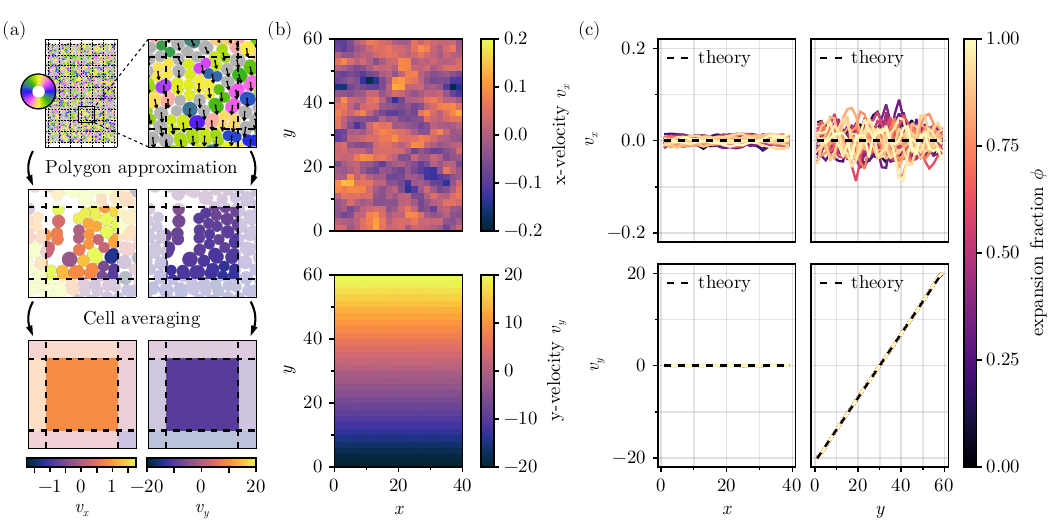}
    \mycaption{\panel{pan:VelFieldCalc} Schematic on the extraction of the velocity fields via area weighting.
    \panel{pan:VelTimeAv} Time averaged velocities of an arbitrary sequential growth simulation with $\phi=0.5$.
    \panel{pan:VelFieldCut} Cuts of the time averaged velocities for all analyzed sequential growth simulations with the incompressible theory in~\cref{app:ContTheory}.
    All velocities are averaged along the not displayed axis}
    \label{fig:apppanel02}
\end{figure*}

In this section we want to briefly lay out the technical approach of deriving the time series of velocity fields, which is then used to calculate the shear tensor in the main text.

While there are other approaches on experimental cell-data based on triangulation~\cite{Merkel_TrianglesBridgeScales2017a}, we choose a simpler approach by deriving the velocities as a coarse-grained square grid and then take central difference derivatives of said grid in space to get the velocity gradient tensor. 

First, we need to determine the velocity of each particle for its respective snapshot.
Instead of using their instantaneous velocities from the force calculations, we compute velocities using central differences from the extracted snapshots.
Because the native simulation time step is dynamic and typically very small, instantaneous velocities are dominated by high-frequency fluctuations that do not accurately reflect the effective particle displacement over the larger intervals between saved frames.
If a particle divides or did not exist in the previous frame, as it was just born in the current snapshot, it is neglected from the velocity calculation, as seen by the empty space in~\cref{pan:VelFieldCalc}. 

In order to extract fields out of the assembly of particles, we approximate the shapes of each cell as a polygon with $32$ edges using the \textit{InPartS} internal logic.
The contribution of each cell to the total velocity in each grid element is then given by the area it covers.
For a square grid with polygon shapes, we can use the highly optimized numerical scheme by Larkin~\cite{Larkin_FORTRAN77Program1988}, but there are also general approaches presented in similar work for more complicated grid geometries~\cite{Zimmer_DimensionalityConfinementReshape2026}.

An example for the time average of the resulting series of $v_x$ and $v_y$ fields is shown in~\cref{pan:VelTimeAv}.
As expected in channel geometries, there is a continuous velocity gradient in y-direction, and almost zero velocities in x direction.
Moreover, the cuts in~\cref{pan:VelFieldCut} show the very good agreement of the time-averaged fields with the incompressible theory derived in the previous~\cref{app:ContTheory}.
However, one can also spot the slight kinks of the $v_y$ velocity right in the outlets ($y \approx 0$ and $y \approx H = 60$).
These are a result of the discrete cell-deletion on the boundaries, which create holes in the cell-aggregate allowing for increased particle movement perpendicular to the channel axis.
\section{Incompressible, isotropic continuum theory}
\label{app:ContTheory}

Here, we want to briefly consider some basic continuum theory of an isotropic, incompressible medium with exponential growth in a channel domain.
We neglect the impact of anisotropic growth and particle geometry as this is only supposed to serve as a sanity check for the measured velocity and strain-rate fields measured on our discrete particle systems.
For a more complete, compressible description including orientation and packing dynamics in a dense growing medium, we refer the interested reader to recent work~\cite{Isensee_DirectedGrowthParticles2026a}.

Under the assumption of incompressibility, the mass continuity equation can be written as

\begin{equation}
    \nabla \cdot \mathbf{v} = \ln(2)\, \alpha = \tilde{\alpha}, \qquad \rho = \rho_c,
\end{equation}

where the density remains at a constant reference value $\rho_c$ by construction.
The microscopic growth rate, which corresponds to the time the number of particles doubles (the rate of division), can be translated to the typical exponential volume growth rate $\tilde{\alpha} = \alpha \ln(2)$, which then enters the continuum theory.
As our overdamped system is governed by Darcy’s law $\rho_c \mathbf{v} = -\zeta \nabla p$, we can rewrite into the following Poisson equation for the pressure

\begin{equation}
    \nabla^2 p = -\frac{\rho_c \,\tilde{\alpha}}{\zeta}.
\end{equation}

In the case of a channel domain, we can estimate the open outlet at the bottom and top as a zero-pressure boundary $p|_{y=0} = p|_{y=H} = 0$ and the lateral sides as periodic, $p|_{x=0} = p|_{x=W}$ and $\partial_x p|_{x=0} = \partial_x p|_{x=W}$.

Because the source term and all boundary conditions are invariant under translations in the x-direction, the unique solution is independent of $x$, meaning that the pressure is constant in the x-direction and the x-velocity vanishes.
This reduces the equation to solve to effectively 1D, which can be solved to give a parabolic pressure profile, thus a linear velocity gradient

\begin{equation}
    p(y) = \frac{\rho_c \, \tilde{\alpha}}{2 \zeta}\, y (H - y) \quad \Rightarrow \quad v_y(y) =  \tilde{\alpha} \biggl(y - \frac{H}{2} \biggr).
\end{equation}

This yields a constant, diagonal shear rate

\begin{equation}
    \boldsymbol{\epsilon} = \frac{1}{2}\biggl[\nabla \mv{v} + (\nabla \mv{v})^{\text{T}} - (\nabla \cdot \mv{v}) \tens{I} \biggr] =
    \begin{pmatrix}
        -\tilde{\alpha}/2 && 0 \\
        0 && \tilde{\alpha}/2
    \end{pmatrix},
\end{equation}

hence predicting extensile deformation towards the open channel ends and contraction perpendicular to the channel axis.
Together with the isotropic expansion rate tensor $\mathbf{e} = \tilde{\alpha} \mathbf{I}/2$, this yields the full symmetric strain rate tensor, which therefore predicts a constant deformation only along the y-axis with rate $\tilde{\alpha}$.

Unfortunately, this is clearly not the case for the discrete particle system, as~\cref{pan:ShearRateSeqGr} shows the $\epsilon_{yy}$ to be very much non-constant across the entire channel domain.
First, it drops off towards the center of the channel, which is due to the particle systems compressibility.
Moreover, the shear rate drops in the immediate vicinity of the outlets, indicating a more isotropic deformation of the material.
This is a consequence of the implementation of the absorbing boundary, whose deletion creates particle-sized holes in the system, which allow for a more free movement of the cells.
However, coarse-graining a quantitatively equivalent continuum model accounting for real system compressibility with a suitable constitutive relation for our highly polydisperse, anisotropic particles interacting with a (non-linear) Hertzian repulsion goes beyond the scope of this work without providing a significantly deeper understanding.
\section{Spatial cell ordering}
\label{app:SpatCellOrd}

\begin{figure*}[htbp]
    \centering
    \includegraphics[width=\linewidth]{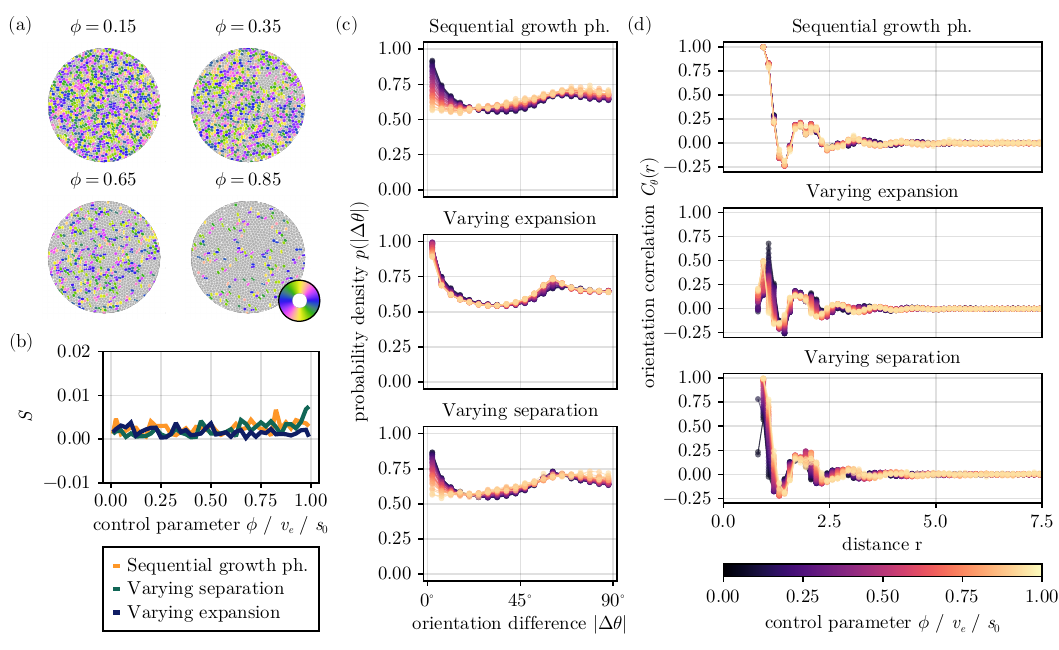}
    \mycaption{\panel{pan:SnapsRound} Representative snapshots of sequential growth simulations in circular, open domains.
    \panel{pan:OriOrderRound} Principal nematic order parameter $S^{\text{stat}}$ (defined via $\tens{Q}$ in~\cref{eq:QTens}) in circular domains across all three growth protocols, with the variance across snapshots shown in the inset.
    \panel{pan:OrderStat} Probability density of the nematic angular difference $\vert{}\Delta \theta\vert{}$ between contacting elongated cells.
    \panel{pan:OrderCorr} Spatial orientation correlation $C_{\theta}(r)$ (\cref{eq:OrderCorr}) of elongated cells across all three simulation sets.}
    \label{fig:appfigure03}
\end{figure*}

For completeness, \cref{fig:appfigure03} extends the circular-domain analysis from~\cref{subsec:OriOrderCorr} across all three growth protocols: sequential growth, pure separation variation, and pure expansion variation.
Representative snapshots for sequential growth are shown in~\cref{pan:SnapsRound}, and \cref{pan:OriOrderRound} shows the corresponding principal nematic order $S^{\text{stat}}$ (\cref{eq:QTens}).
Across all three protocols, $S^{\text{stat}}$ remains close to zero over the entire parameter range, confirming the absence of macroscopic order in shear-free circular confinement (with larger snapshot-to-snapshot variance in the inset when brief separation phases leave fewer elongated cells per frame).

To assess short-range packing directly, \cref{pan:OrderStat} shows the probability density of the angular difference $\vert{}\Delta \theta\vert{}$ between contacting elongated cells. Overall, the distributions are broad across all parameters, indicating relatively weak local orientational correlations. For sufficiently long separation phases, the density exhibits an initial maximum at $\vert{}\Delta \theta\vert{} \approx 0\degree$ (parallel alignment) alongside a more subtle secondary maximum near $\vert{}\Delta \theta\vert{} \approx 60\degree$, reflecting a loose hexagonal-like packing facilitated by the rounded lobes of the dumbbell-shaped cells. Shortening the separation phase (large $\phi$ or $s_0$) flattens the $0\degree$ maximum and shifts probability weight toward intermediate angles, as cells have less time to align and are surrounded by more isotropic neighbors. In contrast, varying the expansion duration barely alters the $\vert{}\Delta \theta\vert{}$ distribution, even though it strongly affects global order in channels (\cref{pan:DoF_chan}). This confirms that short-range neighbor alignment is weak and decoupled from, rather than driving, macroscopic ordering under shear.

Finally, \cref{pan:OrderCorr} confirms that the spatial orientation correlation $C_{\theta}(r)$ (\cref{eq:OrderCorr}) exhibits the same rapid decay and steric layering oscillations across all three growth protocols as shown for sequential growth in~\cref{pan:OCorr_round}.
Because $C_{\theta}(r)$ remains virtually invariant under variations of any of the control parameters, changes in short-range structural correlations can be ruled out as the driver of the macroscopic alignment trends in confinement.

\section{Angular velocity distributions}
\label{app:AngVelDist}

Here we will further detail the distribution of angular velocities and its relationship to the angle distribution described in~\cref{subsec:StrainVars}.

The angular velocity of a single cell $\alpha$ is calculated is calculated as

\begin{equation}
    \omega^{\alpha}(t) = \dot{\theta}_y^{\alpha}(t) \approx \frac{\theta^{\alpha}(t+\Delta t) - \theta^{\alpha}(t - \Delta t)}{2\Delta t}~,
\end{equation}

where the angles are directly estimated from the polar director at both time points. In one sampling interval $\Delta t = 0.1$ the maximal rotation of this angle that can therefore be found is given by $|\omega_{\text{max}}| = 2\pi / (2\Delta t) = 10\pi$, which sets a hard limit to the sampled maximal angular velocity. If a cell actually rotates further by $2\pi + \delta$, it enters the distribution from the over side at $-2\pi + \delta$, now  wrongly being counted as rotation in the other direction. Since at the outer end, the marginal distributions decay to about $p(\omega) \approx 10^{-6}$, we neglect the these overshoots, keeping in mind that the far end of the tails are likely slightly overrepresented by angular velocities beyond our sampling limits.

\begin{figure*}[ht!]
    \centering
    \includegraphics[width=\linewidth]{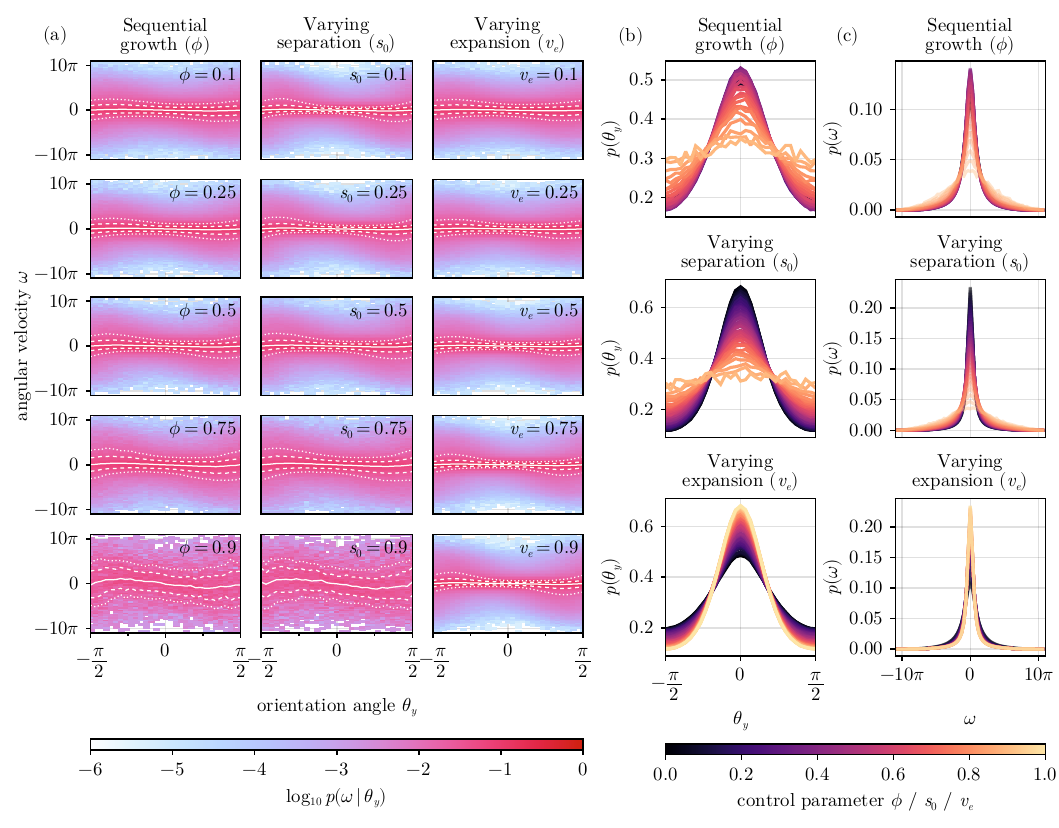}
    \mycaption{\panel{pan:AngVelCondDists} Example conditional distributions of the angular velocity $\omega$ with respect to the angle of the cells backbone axis $\theta_y$ for all three simulation sets. The solid white line indicates the median ($\omega(\theta_y) = 1/2$), while the dashed lines show the quartiles ($\omega(\theta_y) = 1/4$ and $\omega(\theta_y) = 3/4$) and octiles ($\omega(\theta_y) = 1/8$ and $\omega(\theta_y) = 7/8$) further outwards.
    The marginal distribution of \panel{pan:AngDist} the angle $\theta_y$ and \panel{pan:AngVelDist} the angular velocity for all simulation sets.}
    \label{fig:appfigure06}
\end{figure*}

\cref{pan:AngVelCondDists} shows the conditional distribution $p(\omega \mid \theta_y)$ of the angular velocity $\omega$ given the orientation $\theta_y$ of the cells' long axis relative to the $y$-axis, for five control values in each simulation set. Consistent with the conditional variance in~\cref{fig:figure06}, the distributions broaden at every orientation when the separation phase and  the expansion phase is shortened (higher $s_0$ and lower $v_e$), while for sequential growth they are narrowest near the ordering optimum, as seen from the conditional quartiles (dashed) and octiles (dotted). In addition, the distributions are asymmetric between $\theta_y < 0$ and $\theta_y > 0$: for cells tilted clockwise from the $y$-axis ($\theta_y < 0$), the conditional median and the surrounding quantiles are shifted towards positive, counter-clockwise rotation, and for cells tilted counter-clockwise ($\theta_y > 0$) towards negative, clockwise rotation. In both cases, cells preferentially rotate towards the $y$-axis, which directly reflects the ongoing dynamic alignment of the cells with the shear flow.

The corresponding marginal orientation distributions $p(\theta_y)$ in~\cref{pan:AngDist} directly reflect the macroscopic nematic order $S_y^{\text{stat}}$ and its parameter dependence, appearing sharply peaked around $\theta_y = 0$ in high-order regimes. Conversely, the reduction in nematic order when shortening the expansion or separation phase (lower $v_e$ and higher $s_0$, or extreme $\phi$ in sequential growth) manifests as a broad, nearly uniform distribution over $\theta_y$.

Finally, \cref{pan:AngVelDist} displays the marginal angular velocity distributions $p(\omega)$ across the three growth protocols, which combine the conditional dynamics in~\cref{pan:AngVelCondDists} weighted by the orientation distributions in~\cref{pan:AngDist}. Mirroring the conditional trends, $p(\omega)$ broadens substantially in parameter regimes with low orientational order. As discussed in~\cref{subsec:StrainVars}, a broadening of $p(\omega)$ alone cannot distinguish between stronger local flow noise and a less aligned colony containing more rapidly rotating off-axis cells. Taken together with~\cref{pan:AngVelCondDists,fig:figure06}, however, it is clear that both effects reinforce each other: a more uniform shear environment (\cref{subsec:StrainVars}) simultaneously suppresses rotational fluctuations at fixed orientation and enhances macroscopic alignment, with both contributions acting in toghether to sharpen $p(\omega)$.
\section{Orientation dynamics in terms of the separation progress}
\label{app:OriDynSepProg}

\begin{figure*}[htbp]
    \centering
    \includegraphics[width=\linewidth]{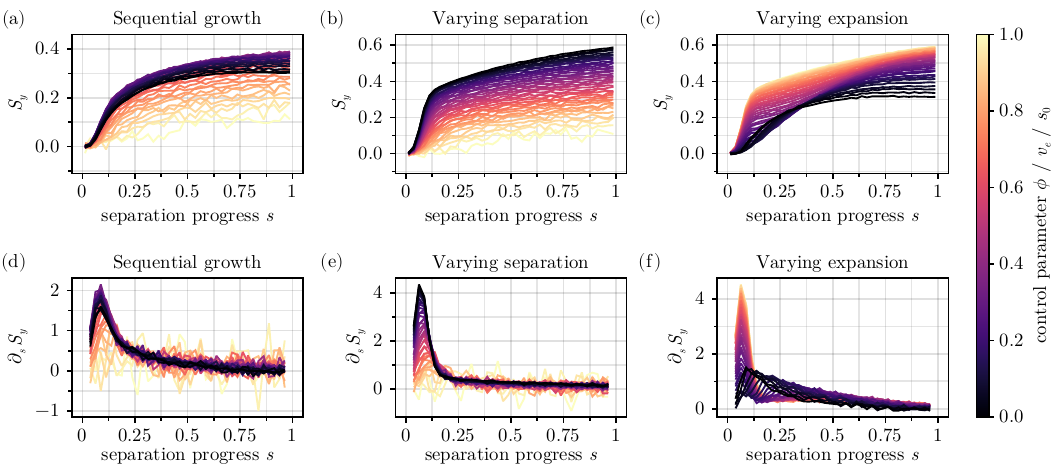}
    \mycaption{Nematic order parameter $S_y$ as a function of the separation progress $s$ for \panel{pan:OriOrderDynSep_border} sequential growth phases and under pure variation of \panel{pan:OriOrderDynSep_vsep} separation and \panel{pan:OriOrderDynSep_vexp} expansion.
    This also shows the same derivative curves as in the main texts~\cref{fig:figure05} for \panel{pan:OriOrderDynDerSep_border} sequential growth and under variation of \panel{pan:OriOrderDynDerSep_vsep} separation and \panel{pan:OriOrderDynDerSep_vexp} expansion.}
    \label{fig:appfigure04}
\end{figure*}

For completeness, \cref{fig:appfigure04} shows the evolution of the nematic order parameter $S_y$ with respect to the separation progress $s$, complementing the growth-progress curves and alignment rates $\partial_s S_y$ discussed in~\cref{subsec:OriOrderDyn} (\cref{fig:figure05}).
Because $s$ directly parameterizes cell elongation rather than elapsed lifetime, all curves span the full interval from $s=0$ to $s=1$ across every proliferation protocol (excluding purely isotropic cells with $s=0$).

In all three cases, $S_y(s)$ displays the two-stage profile analyzed in~\cref{subsec:OriOrderDyn}, consisting of a steep initial rise followed by a much slower increase up to division at $s=1$.
The vertical ranking of the curves mirrors the global alignment amplitude of each parameter choice, peaking around $\phi \approx 0.4$ for sequential growth (\cref{pan:OriOrderDynSep_border}) and running nearly parallel beyond the initial rise when varying the separation duration (\cref{pan:OriOrderDynSep_vsep}) or expansion duration (\cref{pan:OriOrderDynSep_vexp}).
Finally, the stronger fluctuations visible for very short elongation phases, such as large $\phi$ in~\cref{pan:OriOrderDynSep_border}, are purely statistical and stem from fewer cells occupying these brief intervals.
We can also see the transition from the initial steeply increasing order growth to the secondary, much more flat regime to be at an approximately similar position for all parameterizations of all three growth modes, as illustrated by the derivatives in~\cref{pan:OriOrderDynDerSep_border,pan:OriOrderDynDerSep_vsep,pan:OriOrderDynDerSep_vexp} and discussed at length in the main text.
\section{Orientational Order with Orientation Retention}
\label{app:OriRet}

In~\cref{subsec:OriOrderDyn}, we argue that the transient nature of anisotropic elongation introduces a highly relevant alignment time scale into the system, which limits the orientational order particles can reach during their lifetime.
This is directly caused by assigning cells a random orientation at birth, rather than letting them inherit their mother's internal orientation or align with external cues.
Since, for sequential growth phases, this hindrance to ordering was identified as a potential cause for shifting the maximum to $\phi_{\text{max}}\approx 0.375$ away from the point of minimal shear-flow disturbance at around $\phi \approx 0.5$, we test this hypothesis by introducing perfect orientational inheritance at birth, as sketched in~\cref{pan:OriRetSketch}.
This should, in principle, eliminate the decay of orientational order at division, thereby coupling the degree of order solely to the shearing of the collective flow.

\begin{figure*}[htbp]
    \centering
    \includegraphics[width=\linewidth]{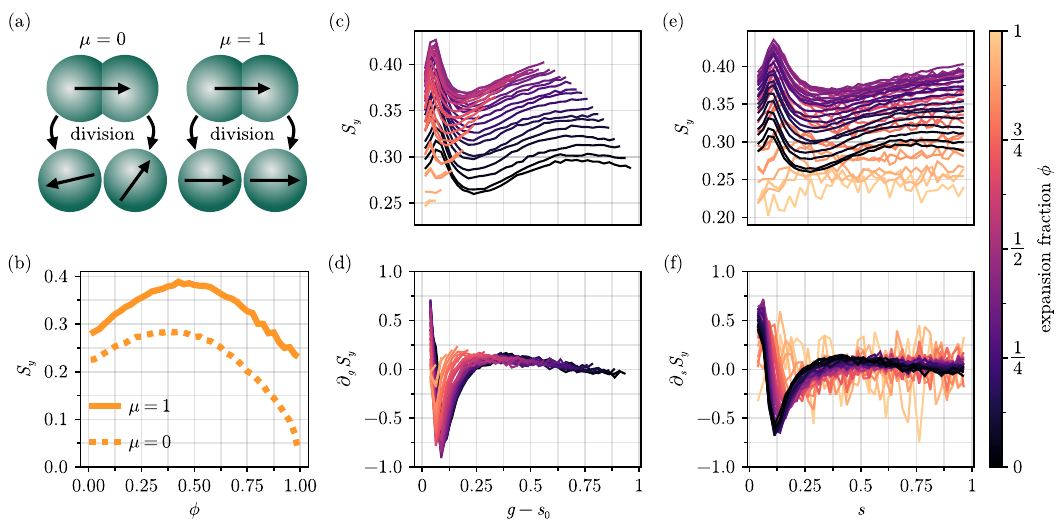}
    \mycaption{\panel{pan:OriRetSketch} Sketch showing the retention of orientation after division.
    For the memory parameter $\mu=0$, a new orientation is drawn from a uniform distribution, while for $\mu=1$, the two daughters inherit the orientation of their mother after birth.
    \panel{pan:OriOrderRet} Comparison of the orientational order with and without full orientation retention for sequential growth phases of varying proportions.
    \panel{pan:OriDynRet} Evolution of the degree of order along the channel axis, $S_y$, and \panel{pan:OriDynRetDer} its rate of change with respect to $g$ as a function of the shifted growth progress $g - s_0$ with orientation inheritance.
    Similarly, evolution of \panel{pan:OriDynSepRet} the degree of order and \panel{pan:OriDynSepRetDer} its rate of change with respect to $s$ as a function of the separation progress for $\mu=1$.}
    \label{fig:appfigure05}
\end{figure*}

\cref{pan:OriOrderRet} compares the nematic order parameter $S_y$ (\cref{eq:order}) for cell aggregates with no ($\mu=0$) and perfect ($\mu=1$) orientational inheritance.
As expected, the degree of order is significantly enhanced across all expansion fractions $\phi$ when cells inherit their mother's orientation, and the maximum is visibly shifted to the right to around $\phi\approx 0.425$.

In~\cref{pan:OriDynRet}, the degree of order is binned according to the cells' shifted growth progress.
Across all $\phi$, the order exhibits an initial steep increase followed by a drop toward a minimum, before steadily rising again to reach its initial value, since the degree of alignment at division must mirror what cells have at the start of their elongation phase.
While the exact mechanism behind this initial steep increase and strong decline, also illustrated by the rate of change in~\cref{pan:OriDynRetDer}, is hard to disentangle, it is likely very similar to the emergence of the regimes without orientational inheritance shown in~\cref{fig:figure05}: while small, relatively isotropic cells around $g-s_0 \approx 0.1$ can easily adapt to the global shear flow, they become increasingly elongated and lobed, which reduces their rotational mobility and causes them to interlock more easily with their neighbors.
As a result, they may increasingly get stuck in hexagonal configurations (discussed in \cref{app:SpatCellOrd}) as they are perturbed by the overall isotropic noise of the collective flow field.
This shape coupling is once again supported by~\cref{pan:OriDynSepRet} and~\cref{pan:OriDynSepRetDer}, which locate the transition in order at very similar values of separation progress for any proportion of isotropic and anisotropic growth.

In conclusion, we indeed find that orientation inheritance shifts the order maximum closer to $\phi\approx 0.5$ while increasing the overall degree of alignment.
This further supports the conclusion of~\cref{subsec:OriOrderDyn}, which attributes the mismatch between minimal noise in the shear flow and maximal ordering to the finite alignment time, as the two match quite closely once this time scale is absent.
We also observe very similar trends in the evolution of order with respect to the time elapsed since the start of separation and the particle anisotropy as when orientation is drawn at birth, with the key difference that the initial and final values must naturally match.
At the same time, the strong variation of order across a cell's lifetime is even more striking here, since one might expect a steady equilibrium in the absence of a hard reset after each division.

\end{document}